\documentclass[a4paper,fleqn]{cas-sc}

\usepackage[authoryear,longnamesfirst]{natbib}
\usepackage{amsmath,amssymb}
\usepackage{booktabs}
\usepackage{tabularx}
\usepackage{array}
\usepackage{eurosym}
\usepackage{float}
\usepackage{xurl}
\makeatletter
\apptocmd{\maketitle}{%
  \hypersetup{%
    pdfauthor={Sivalingam Thangavel},%
    pdfsubject={A control-based framework for demurrage and detention}%
  }%
}{}{}
\makeatother

\ExplSyntaxOn
\cs_set:Npn \__first_footerline:
{
  \group_begin:
  \small
  \sffamily
  \ifnum\theblind>0\relax
  \else
    \__short_authors:
  \fi
  \group_end:
}
\ExplSyntaxOff

\newtheorem{proposition}{Proposition}
\newtheorem{corollary}{Corollary}
\newdefinition{remark}{Remark}
\newproof{pf}{Proof}

\newcolumntype{Y}{>{\raggedright\arraybackslash}X}

\begin{document}
\let\WriteBookmarks\relax
\def\floatpagepagefraction{1}
\def\textpagefraction{.001}

\shorttitle{A Control-Based Framework for Demurrage and Detention}

\shortauthors{S. Thangavel}

\title [mode = title]{When Does a Charge Move Cargo? A Control-Based Framework for Demurrage and Detention Above Compensatory Cost}

\nonumnote{Submitted to the Federal Maritime Commission Research Symposium on Demurrage and Detention, March 31, 2027.}

\author[1]{Sivalingam Thangavel}[orcid=0009-0009-4891-8519]
\cormark[1]
\ead{th.sivalingam@gmail.com}

\affiliation[1]{organization={Independent Researcher},
            state={California},
            country={USA}}

\cortext[1]{Corresponding author}

\begin{abstract}
Demurrage and detention charges are justified as incentives for freight fluidity, yet regulators lack a test of how far they may exceed compensatory cost. This paper develops a control-based framework for that test. Each charged day is classified as actionable, when the billed party can move the container, or blocked, when it cannot, operationalizing the Commission's controllable and uncontrollable factors. A model of pickup, precaution and carrier capacity yields four results. Charges on blocked days are transfers unless they change earlier precaution. The efficient blocked-day charge never exceeds compensatory cost; it falls with the merchant's own cost of delay and is zero when only the carrier can prevent the delay. When the blocked-day payment is a share of the tariff and the carrier has more preventive leverage than the merchant, raising the tariff can lengthen dwell, so feasible fees can have an upper limit. Operational limits and free time set a floor on dwell that no fee can breach. Compensatory cost is measured as the change in a carrier's optimal repositioning cost when a return is delayed. Partial pass-through to the party dispatching the move raises the required fee in proportion when blocked-day payments are independent of the tariff, but under a linked payment it can eliminate every feasible fee. A synthetic numerical study, including an empty-container detention case, computes the minimum fee meeting a stated target, the robust fee across scenarios and cases with no feasible fee. Results depend on assumed behavioral parameters; a validation design is specified.
\end{abstract}


\maketitle

\section{Introduction}\label{sec:intro}

Demurrage and detention charges serve two purposes that are rarely separated. They compensate carriers and terminals for space and equipment used beyond free time, and they encourage merchants to retrieve cargo and return containers promptly \citep{FMC2015,FIATA2018}. The Commission's Interpretive Rule made the second purpose the benchmark: it asks whether charges are serving their intended purpose as financial incentives to promote freight fluidity \citep[46 C.F.R.\ \S~545.5]{FMC2020}. The rule did not say how large a charge must be to serve that purpose. It declined to adopt a cost-based standard and adopted none of the proposed caps or mitigation options for government inspections \citep{FMC2020}.

The level question has since become pressing. Nine large carriers billed about \$8.9 billion and collected about \$6.9 billion in DnD between 2020 and 2022 \citep{FMC2024}. The 2024 billing rule requires invoices to state availability dates, free-time dates and a statement that the carrier did not contribute to the charges \citep{FMC2024}. The Commission's advisory committee has recommended that charges during government holds be limited to \emph{up to} 25\% of the contracted or published amount, and has noted that a flat fee could be considered instead \citep{NSAC2022}. In 2026 the D.C.\ Circuit upheld a Commission order finding detention charged during a holiday port closure unreasonable, including the finding that the charges could not be justified as compensation without evidence of the carrier's costs \citep{FMC2026}. Both developments raise the question this paper addresses: which charge levels can be shown to serve fluidity, and on which days.

Billing totals show the scale of the issue, but they cannot show whether any premium is needed. The academic literature supplies optimal schedules but not a test. Optimal storage prices combine a Ramsey term, a capacity term and an elastic-arrivals term \citep{HolguinVeras1999,HolguinVeras2006}. Free-time limits and daily rates have been derived for terminal operators \citep{Kim2007,Martin2014}. Two-stage games show that free-time decisions between carriers and hinterland operators are not always coordinated \citep{Yu2015,Yu2018}. These models find a profit- or cost-optimal schedule for an assumed response; they do not ask what fee a stated fluidity target requires when the payer and the party able to act differ. The closest compensatory benchmark compares accumulated charges with daily ocean freight earnings \citep{Kolacz2024}. It does not model behavior. No study in the literature reviewed for this paper estimates the causal response of dwell to charge levels.

The paper asks one question: \textbf{how much, if anything, must DnD charges exceed compensatory cost to meet a stated freight-fluidity target, given who can act and who bears the charge?} It answers in three parts.

The paper's classification of each charged day as actionable or blocked is an operational version of the ``controllable and uncontrollable factors'' that the Commission's call asks researchers to identify.

\begin{itemize}
\item \textbf{RQ1. What cost is attributable to one additional day?} Section~\ref{sec:cost} defines compensatory cost as the change in a carrier's optimal repositioning cost when a return is delayed, and shows why the level of a shadow price is the wrong measure.
\item \textbf{RQ2. What fee meets the target, and what premium does it imply?} Section~\ref{sec:model} derives the set of fees that meet a target, its lower and upper limits, and the conditions under which it is empty. Section~\ref{sec:numerical} computes it.
\item \textbf{RQ3. How do control, payment and capacity change the answer?} Section~\ref{sec:model} shows how the efficient blocked-day charge depends on who can prevent delay, how linking that charge to the tariff can reverse the effect of a higher tariff, and how partial pass-through raises the required fee.
\end{itemize}

The contribution is a framework, not an estimate. The blocked-day result applies the theory of incentives when two parties can each reduce a shared loss \citep{Bhattacharyya1995,Corbett2005} and of team incentives with a budget-breaking third party \citep{Holmstrom1982} to DnD. What is new is the application: a single rule that places the petition, FIATA and advisory-committee positions on one scale; the finding that linking blocked-day payments to the tariff can create an upper limit on effective fees; and a reproducible procedure, from inputs to a feasible fee set, including cases where no fee works.

\begin{figure}[pos=H]
  \centering
  \includegraphics[width=\textwidth]{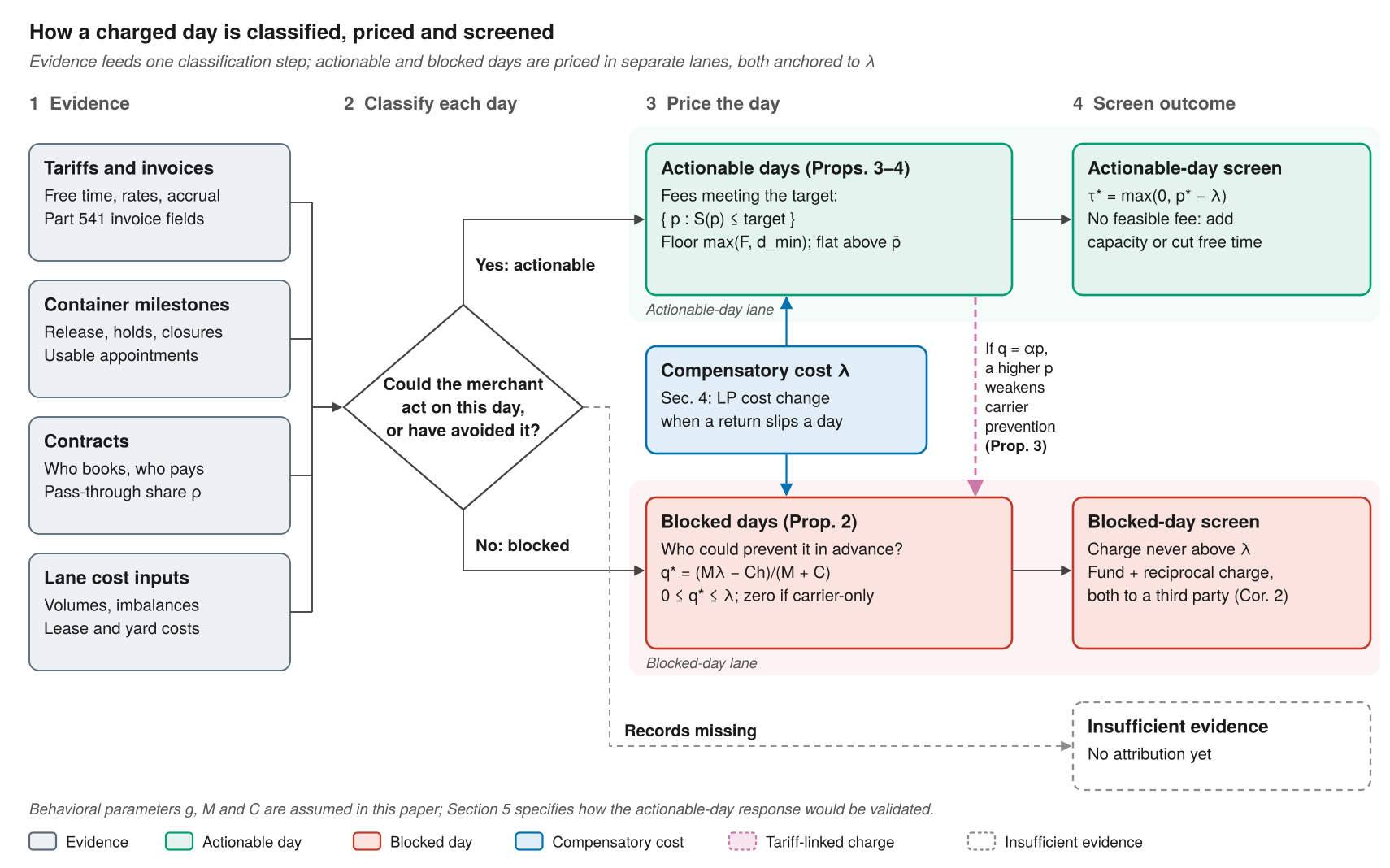}
  \caption{Architecture of the control-based framework. Column 1: evidence. Column 2: classification of each charged day, including days avoidable by an earlier feasible action. Column 3: pricing rules for actionable days (Propositions~\ref{prop:linked}--\ref{prop:monotone}) and blocked days (Proposition~\ref{prop:blocked}), both using compensatory cost $\lambda$ (Section~\ref{sec:cost}). Column 4: screen outcomes. Colors mark day types consistently across Figures~\ref{fig:fig1}--\ref{fig:fig3}: green for actionable days, dark red for blocked days, blue for compensatory cost, reddish purple for the tariff-linked charge, gray dashed for insufficient evidence. The behavioral parameters are assumed in this paper and are to be validated (Section~\ref{sec:validation}).}\label{fig:fig1}
\end{figure}

Figure~\ref{fig:fig1} shows the framework as a four-stage pipeline. Evidence on tariffs, container milestones, contracts and lane costs feeds a single classification of each charged day. Actionable and blocked days are then priced in separate lanes, both anchored to compensatory cost $\lambda$, and each lane ends in a screen outcome. Days without adequate records go to ``insufficient evidence''. The dashed link marks the coupling that arises when the blocked-day charge is a share of the tariff (Proposition~\ref{prop:linked}).

Section~\ref{sec:background} reviews the institutional record and literature. Section~\ref{sec:model} presents the model. Section~\ref{sec:cost} defines compensatory cost. Section~\ref{sec:validation} sets out a validation plan. Section~\ref{sec:numerical} reports the numerical study. Section~\ref{sec:implications} discusses implementation, the legal basis for each recommendation and limitations. Section~\ref{sec:conclusion} concludes.

\section{Institutional Background and Literature}\label{sec:background}

\subsection{The regulatory record}

The 2015 staff report on selected U.S.\ ports found that free time is generally counted in working days but charges accrue on calendar days, except in California, where state law prevents demurrage from accruing on non-working days \citep{FMC2015}. It found no formula for extending free time and noted that the carrier's opportunity cost of equipment held past free time does not change because of terminal delays.

The \citet{Coalition2016} petitioned for an interpretive rule that distinguished regimes by who was unable to act. If a carrier or terminal could not tender cargo or accept equipment, no charges should accrue. If an area-wide event prevented the merchant from acting, only compensatory charges should apply. The petition asked that a method for measuring the carrier's opportunity cost of equipment be developed. None was.

The 2020 Interpretive Rule adopted the Incentive Principle, with cargo availability, empty-container return, notice and government inspections as applications \citep{FMC2020}. It is not limited to its listed factors and allows the Commission to consider other evidence and extenuating circumstances (46 C.F.R.\ \S~545.5(c), (f)); it sets no rates, caps or cost measures. Fact Finding 29 found that some carriers were not in full compliance \citep{FMC2022}. The 2024 billing rule requires standardized invoice content and relieves the billed party of paying invoices issued more than 30 days after the charge was last incurred. When a non-vessel-operating common carrier bills onward, the 30 days run from the date of the invoice it received (46 C.F.R.\ \S~541.7). The provision defining who may be billed (46 C.F.R.\ \S~541.4) was set aside by the D.C.\ Circuit \citep{WSC2025}, reopening the question of whether the billed party is the party that controls the delay.

Two further items bear directly on this paper. First, the \citet{NSAC2022} recommendation on government holds is a ceiling, not a fixed share: charges of up to 25\% of the contracted or published amount, no dwell fees or tiered structure, no charge if the hold is released and the container removed within free time, and a flat fee as an alternative. Second, in \emph{Evergreen Shipping Agency (America) Corp.\ v.\ FMC} the D.C.\ Circuit first remanded the Commission's order \citep{Evergreen2024} and, after remand, upheld it \citep{Evergreen2026}. The underlying dispute concerned detention billed to a trucker for a late return during a holiday port closure \citep{FMC2026}.

\citet{FIATA2018} separates the compensation and encouragement purposes of DnD and recommends that only the compensation element be charged when government action blocks a container. European courts have treated DnD as a compensation clause subject to reduction, and have limited recovery after a long period to the container's replacement value \citep{CLECAT2020}.

\subsection{Pricing and incentive theory}

Welfare-optimal storage pricing extends the inverse-elasticity rule with capacity constraints \citep{HolguinVeras1999} and elastic arrivals \citep{HolguinVeras2006}. \citet{Kim2007} derive free-time limits and daily rates from delivery-time distributions. \citet{Martin2014} add stochastic yard flows and off-dock migration. \citet{Sauri2011} show the optimal schedule may include a non-zero flat rate. \citet{Yu2015} model customers paying carriers for storage at terminals with which they have no contract. \citet{Yu2018} show that a decentralized carrier--hinterland system is not always coordinated. \citet{Legros2019} study detention structure and container reuse. These models assume the behavioral response and treat post-free-time dwell as chosen by the customer.

A separate literature studies contracts when two parties can each reduce a shared loss. Linear sharing rules are optimal under double-sided moral hazard with risk-neutral parties \citep{Bhattacharyya1995}. In supply chains, shared-savings contracts induce the best attainable effort from both sides \citep{Corbett2005}. With budget balance, no sharing rule achieves first-best effort from a team, but a third party that breaks the budget can restore it \citep{Holmstrom1982}. Section~\ref{sec:blocked} applies these results to blocked days.

\subsection{Empirical evidence}

Dwell has been decomposed into operational, transactional and discretionary components \citep{Alli2015}, with transactional time dominant in some ports \citep{Nwokedi2022}. Customs, trader and terminal contributions to delay have been quantified \citep{Hoffmann2021}. Dwell distributions are heavy-tailed and right-censored \citep{Refas2011}. In the United States, the PierPASS peak-hour fee shifted a significant share of cargo to off-peak hours \citep{Giuliano2008}. That is a shift in timing, not evidence on total dwell. \citet{Fazi2018} model inland planning under DnD regimes; their behavior is assumed, not observed. The evidence can inform the timing of pickups, not the response of total dwell to charge levels.

\subsection{The gap}

Table~\ref{tbl:gap} summarizes how this paper relates to the existing literature and policy proposals.

\begin{table}[pos=H]
\caption{Comparison with existing literature and policy proposals.}\label{tbl:gap}
\footnotesize
\begin{tabularx}{\textwidth}{@{}YYYYYY@{}}
\toprule
Work & Compensatory benchmark & Behavioral response & Blocked delay & Evidence type & Output \\
\midrule
\citet{Kim2007}; \citet{Martin2014} & Terminal operating cost & Assumed distribution & Not distinguished & Model & Optimal free time and rate \\
\citet{HolguinVeras1999,HolguinVeras2006} & Marginal cost with capacity price & Assumed elasticities & Not distinguished & Model & Welfare-optimal prices \\
\citet{Yu2018} & Carrier holding and opportunity cost & Game-theoretic & Not distinguished & Model & Free detention time \\
\citet{Kolacz2024} & Daily ocean freight earnings & None & Discussed legally & Published tariffs and freight data & Charge-versus-cost comparison \\
\citet{Coalition2016}; \citet{FIATA2018}; \citet{NSAC2022} & Undefined & None & Suspension, compensation only, or up to 25\% & Policy proposals & Proposals \\
\textbf{This paper} & Change in optimal repositioning cost from a delayed return & Assumed; validation design specified & Two-sided prevention; linked versus independent payments & Proofs and synthetic numerical study & Feasible fee set, required premium, screen \\
\bottomrule
\end{tabularx}
\end{table}

\section{A Control-Based Model}\label{sec:model}

\subsection{Setup and clocks}

Consider an import container. Its clock starts when it is first available for pickup: discharged, released by customs and the carrier, and physically accessible. Days after that point are of two kinds. On an \textbf{actionable} day the merchant (the consignee or its agent) can move the container: it is released, the gate is open, a usable appointment, a chassis and a receiving window exist. On a \textbf{blocked} day it cannot: a government hold, a closure, no usable appointment, or carrier-caused unavailability. Overlapping causes count once. A blocked day that the merchant could have avoided by an earlier feasible action, such as a pickup on the last gate day before a weekend, is classified as actionable (Figure~\ref{fig:fig3}).

Let $d$ be actionable dwell and $D_u$ blocked dwell, so total dwell is $D = D_u + d$. The paper adopts a \textbf{stop-the-clock} convention: free time $F$ counts only actionable days; blocked days neither consume free time nor are charged at the tariff. Actionable days beyond free time are charged $p$ per day. Blocked days are charged $q$ per day, with $0 \le q \le p$. Calendar-day billing, where blocked days also consume free time, changes the bookkeeping but not the results below, which concern the marginal effect of each charge.

The carrier incurs compensatory cost $\lambda$ per container-day held (Section~\ref{sec:cost}). The merchant incurs its own cost $h \ge 0$ for each blocked day: inventory carrying cost, missed sales, rebooked trucks.

\subsection{Actionable days and the merchant's choice}

The merchant obtains value $v(d)$ from keeping the container on actionable days, with $v$ increasing and strictly concave. It solves
\begin{equation}
\max_{d \ge d_{\min}} \; v(d) - p\,(d - F)^{+}
\end{equation}
where $d_{\min}$ is the shortest actionable dwell feasible given appointments, chassis and receiving capacity. Because the first $F$ days are free and $v$ is increasing, the merchant never leaves before free time ends. With $g(p)$ defined by $v'(g(p)) = p$,
\begin{equation}
d^{*}(p) = \max\{F,\; d_{\min},\; g(p)\}.
\end{equation}

The fee works only where $g(p)$ exceeds both free time and the operational floor. Call $d_{\text{floor}} = \max\{F, d_{\min}\}$ the floor on actionable dwell. A fee can never push dwell below it; shortening free time is a separate lever.

\begin{proposition}[Blocked-day charges are transfers]\label{prop:transfer}
If the blocked-day charge $q\,D_u$ does not depend on the merchant's choice of $d$, then $\partial d^{*}/\partial q = 0$, and the charge transfers $q\,\mathbb{E}[D_u]$ from merchant to carrier without changing actionable dwell.
\end{proposition}

\begin{pf}
The term $q\,D_u$ enters the objective additively and does not depend on $d$, so it does not enter the first-order condition or the constraint set. With quasi-linear utility there is no income effect.\end{pf}

The proposition holds the length of blocked delay fixed. If either party can shorten future blocked delay through earlier action, blocked-day charges can have an incentive role, which Section~\ref{sec:blocked} models. It also excludes charges contingent on $d$. A weekend-accrual rule is contingent: a merchant that has not picked up by the last gate day pays for the weekend. Those weekend days are actionable under the classification above, and Section~\ref{sec:validation} uses that notch for validation.

\subsection{Blocked days with two-sided prevention}\label{sec:blocked}

Both sides can often shorten blocked delay in advance. The merchant takes precaution $e$ (complete filings, early customs entry, trusted-trader status) at cost $a_m e^{2}/2$. The carrier or terminal supplies capacity $s$ above its baseline (gate hours, labor, appointment supply) at cost $a_c s^{2}/2$. Expected blocked delay is
\begin{equation}
\mathbb{E}[D_u] = D_0 - \beta_m e - \beta_c s \;\ge 0.
\end{equation}
It is convenient to write $M = \beta_m^{2}/a_m$ and $C = \beta_c^{2}/a_c$ for each side's effective leverage: the days of blocked delay removed per dollar of daily incentive. The merchant bears $q + h$ per blocked day. The carrier receives $q$ and bears $\lambda$, so its net cost per blocked day is $\lambda - q$. Each minimizes its own cost:
\begin{equation}
e^{*} = \frac{\beta_m (q + h)}{a_m}, \qquad s^{*} = \frac{\beta_c \max\{0,\, \lambda - q\}}{a_c}.
\end{equation}
The social resource cost of blocked delay, counting both parties' delay costs, is
\begin{equation}
W(q) = \frac{M (q+h)^{2}}{2} + \frac{C (\lambda - q)^{2}}{2} + (\lambda + h)\left[D_0 - M(q+h) - C(\lambda - q)\right] \quad \text{for } q \le \lambda.
\end{equation}
If the two best responses together would remove more than $D_0$, expected blocked delay is zero and further effort is wasted. Any pair of efforts that just removes $D_0$, with neither party above its best response, is then an equilibrium; the numerical study selects the least-cost such pair.

\begin{proposition}[Efficient blocked-day charge]\label{prop:blocked}
Suppose $M + C > 0$ and blocked delay remains non-negative at the relevant effort levels. Then $W$ is strictly convex on $[0, \lambda]$ and the unconstrained minimizer is
\begin{equation}
q^{\circ} = \frac{M\lambda - C h}{M + C}.
\end{equation}
The efficient feasible charge is $q^{*} = \min\{p,\; \max\{0,\, q^{\circ}\}\}$. In particular $q^{*} \le \lambda$; equality requires $C = 0$.
\end{proposition}

\begin{pf}
Differentiating gives $W'(q) = M(q - \lambda) + C(q + h)$ and $W''(q) = M + C > 0$. Setting $W'(q) = 0$ gives $q^{\circ}$. Because $W$ is convex, the constrained optimum is $q^{\circ}$ clipped to the feasible interval $[0, p]$. Since $C h \ge 0$, $q^{\circ} \le \lambda M/(M+C) \le \lambda$. For $q > \lambda$ the carrier's capacity is zero while merchant precaution exceeds its first-best level, so $W$ is higher still.\end{pf}

If $M = C = 0$, $W$ does not depend on $q$, and efficiency does not select a charge. Zero is then a policy default that minimizes transfers. If $q^{\circ} < 0$, efficiency would call for the carrier to pay the merchant for blocked days; a non-negative charge stops at zero.

\begin{corollary}[The regulatory positions are special cases]\label{cor:regulatory}
\begin{enumerate}[(a)]
\item \emph{Carrier- or terminal-only leverage} ($M = 0$): $q^{*} = 0$, full suspension, as in the petition's rule for carrier-caused unavailability \citep{Coalition2016}.
\item \emph{Merchant-only leverage} ($C = 0$): $q^{*} = \min\{p, \lambda\}$, compensation only, as in \citet{FIATA2018} guidance. An area-wide event fits this case only if the merchant can act ahead of it, for example by picking up before a forecast storm. An unforecast closure that neither side can affect falls under the zero-leverage default.
\item \emph{A ceiling of $0.25p$} \citep{NSAC2022} never binds when $0.25p \ge \lambda$, because $q^{*} \le \lambda$. Charging at the ceiling then exceeds the efficient charge.
\item \textbf{Blocked-day charges above compensatory cost are never efficient.} The merchant's own delay cost pushes the efficient charge further below $\lambda$.
\end{enumerate}
\end{corollary}

\begin{corollary}[Paying into a fund, and the reciprocal charge]\label{cor:fund}
First-best precaution and capacity are $e^{FB} = \beta_m(\lambda+h)/a_m$ and $s^{FB} = \beta_c(\lambda+h)/a_c$. If the charge is paid to the carrier (budget balance) and the unconstrained optimum is feasible, $0 \le q^{\circ} \le p$, the minimum loss relative to first best is
\begin{equation}
W(q^{\circ}) - W^{FB} = \frac{M\,C\,(\lambda + h)^{2}}{2\,(M + C)}.
\end{equation}
If the merchant instead pays $\lambda$ per blocked day into a fund while the carrier keeps bearing $\lambda$, merchant precaution reaches first best but carrier capacity does not, and the loss is $C h^{2}/2$. First best requires, in addition, that the carrier pay $h$ per blocked day into the same fund. If the carrier's reciprocal charge is set at $\tilde{h}$ instead of $h$, the loss is $C(h - \tilde{h})^{2}/2$.
\end{corollary}

\begin{pf}
First best minimizes total cost over $(e, s)$ directly. Under the fund the merchant's marginal cost is $\lambda + h$ and the carrier's is $\lambda$; substitution gives the loss. With a reciprocal charge $\tilde{h}$, the carrier's marginal cost is $\lambda + \tilde{h}$, so its capacity differs from first best by $\beta_c(h - \tilde{h})/a_c$ and the loss is $C(h - \tilde{h})^{2}/2$, which is zero at $\tilde{h} = h$.\end{pf}

The corollary holds only under four conditions:
\begin{itemize}
\item \textbf{Who receives the payments.} Both payments must go to a third party whose payouts do not depend on either party's blocked days. If the carrier's charge $h$ were paid to the merchant, the merchant's net cost per blocked day would fall back to $\lambda$ and its precaution below first best. If the fund's proceeds were rebated to the carrier in proportion to blocked days, the carrier's incentive would collapse as under budget balance. Lump-sum rebates do not affect incentives.
\item \textbf{Feasible charges.} The merchant must be chargeable $\lambda$ on blocked days. Where blocked-day charges are limited to the tariff ($q \le p$) and $p < \lambda$, the fund can collect only $p$ from the merchant, and merchant precaution falls short of first best.
\item \textbf{Non-negative delay.} The interior formulas require $D_0 \ge (M + C)(\lambda + h)$. Otherwise first-best effort would remove more than all expected blocked delay, the optimum is a corner with $\mathbb{E}[D_u] = 0$, and efforts must be recomputed with the constraint binding.
\item \textbf{Measurement and administration.} The reciprocal charge must be set in advance from an estimate of $h$, and the loss grows with the square of the error. The costs of running the fund are not modeled.
\end{itemize}

This is \citet{Holmstrom1982}'s budget-breaking logic applied to blocked days. Paying the merchant's charge to a third party removes the conflict between collecting the charge and preventing the delay. A charge on the carrier, also paid to the third party, is still needed for its capacity incentive to reflect the merchant's delay cost. Whether a fund ever beats the best budget-balanced charge depends on $h$: the fund loss $Ch^{2}/2$ is smaller whenever $h^{2}(M+C) < M(\lambda+h)^{2}$. Section~\ref{sec:holds} reports both losses by hold type.

\subsection{Linked blocked-day charges}\label{sec:linked}

Current practice often links the blocked-day charge to the tariff. Calendar-day accrual sets $q = p$, and a percentage rule sets $q = \alpha p$. Substituting $q = \alpha p$ into Section~\ref{sec:blocked} gives mean blocked delay as a function of the tariff.

\begin{proposition}[Linked charges can lengthen dwell]\label{prop:linked}
Let $q = \alpha p$ with $\alpha \in (0, 1]$, paid to the carrier. Under the assumptions of Proposition~\ref{prop:blocked},
\begin{equation}
\mathbb{E}[D_u](p) = \begin{cases} D_0 - Mh - C\lambda + \alpha\,(C - M)\,p, & \alpha p \le \lambda, \\ D_0 - M(\alpha p + h), & \alpha p > \lambda. \end{cases}
\end{equation}
\begin{enumerate}[(i)]
\item Where $\alpha p < \lambda$, $\partial\,\mathbb{E}[D_u]/\partial p = \alpha(C - M)$, so a higher tariff lengthens blocked delay whenever the carrier has more leverage than the merchant.
\item Where $\alpha p \ge \lambda$, the carrier has no incentive to supply capacity above its baseline, and all prevention falls on the merchant.
\item If $C > M$ and actionable dwell has reached its floor, mean total dwell rises strictly with $p$ on $(\bar{p}, \lambda/\alpha)$, where $\bar{p}$ is the fee at which $g(\bar{p}) = d_{\text{floor}}$.
\end{enumerate}
\end{proposition}

\begin{pf}
Substitute the best responses of Section~\ref{sec:blocked} with $q = \alpha p$. For $\alpha p > \lambda$, the carrier's net cost is negative and $s^{*} = 0$. For $p > \bar{p}$, actionable dwell is constant at $d_{\text{floor}}$, so the change in mean total dwell equals the change in $\mathbb{E}[D_u]$.\end{pf}

The mechanism does not depend on the merchant's own delay cost: $h$ shifts the level of blocked delay, not its slope in $p$. Part~(ii) is a sharper statement about current practice. Whenever the carrier collects at least its compensatory cost on blocked days, as under calendar-day accrual at any tariff above $\lambda$, it has no fee-based reason to prevent them. The result needs the recipient of $q$ to control capacity. If a terminal supplies the slots while an unrelated carrier collects $q$, the link runs through the contract between them and must be modeled separately.

\begin{remark}[Meeting a target is not the same as efficiency]\label{rem:efficiency}
Under an unrestricted link, fees above $\lambda/\alpha$ can meet a fluidity target again, because merchant precaution keeps rising with $\alpha p$ while the carrier contributes nothing. Those fees charge merchants more than $\lambda$ per blocked day, which Corollary~\ref{cor:regulatory}(d) rules out as inefficient, and they shift all prevention onto merchants at a higher resource cost. A link capped at compensatory cost, $q = \min\{\alpha p, \lambda\}$, is consistent with Corollary~\ref{cor:regulatory}(d). Under the cap, for $p \ge \lambda/\alpha$ the carrier's net cost is zero and merchant precaution is fixed, so mean blocked delay is constant at $D_0 - M(\lambda + h)$. What happens at high fees then depends on whether that constant level leaves room for the target once actionable dwell reaches its floor. If $D_0 - M(\lambda + h) + d_{\text{floor}} > \bar{\mu}$, mean dwell exceeds $\bar{\mu}$ at every fee with $\alpha p \ge \lambda$, even with actionable dwell at its floor, so any feasible fees lie below $\lambda/\alpha$ in a bounded set, which can be empty; this is the import baseline of Section~\ref{sec:numerical}. If $D_0 - M(\lambda + h) + d_{\text{floor}} \le \bar{\mu}$, every sufficiently high fee meets the target and the feasible set is unbounded above; this is the detention example of Table~\ref{tbl:detention}. Either way, the cap removes the fees that meet the target only by charging merchants more than $\lambda$.
\end{remark}

\subsection{Feasible fees, saturation and the required premium}

Let the fluidity metric be the share of containers whose total dwell exceeds $k$ days, $S(p) = \Pr[D_u + d^{*}(p) > k]$. With integer days, ``nine days or longer'' means $D > 8$.

\begin{proposition}[Monotonicity and saturation with independent blocked-day charges]\label{prop:monotone}
Suppose the distribution of $D_u$ does not depend on $p$ (for example, $q$ is fixed or paid into a fund). Then:
\begin{enumerate}[(i)]
\item $S$ is non-increasing in $p$, and constant for $p \ge \bar{p}$.
\item $S$ is strictly decreasing at $p < \bar{p}$ only if some probability mass crosses the threshold. With a continuous density $f_u$ of $D_u$, $S'(p) = f_u(k - g(p))\,g'(p)$, which is negative where $f_u(k - g(p)) > 0$. With daily data, $S$ is a step function.
\item A target $\bar{S}$ is attainable by some fee only if $\bar{S} \ge \Pr[D_u + d_{\text{floor}} > k]$.
\end{enumerate}
\end{proposition}

\begin{pf}
$d^{*}$ is non-increasing in $p$ and constant once $g(p) \le d_{\text{floor}}$. $S$ is the probability that $D_u$ exceeds $k - d^{*}(p)$, which is non-increasing in $p$; its derivative follows from the chain rule where $f_u$ exists. Part~(iii) is $S$ evaluated at the floor.\end{pf}

A flat response once constraints bind is \textbf{saturation}. It is not the same as diminishing marginal returns before that point, which would require more structure on $g$. With heterogeneous merchants, aggregate saturation occurs only when every type has reached its floor, and need not occur at any finite common fee. Revenue need not rise after saturation either: if every remaining day falls inside free time, no further charges accrue.

Under linked charges, Proposition~\ref{prop:linked} means $S$ need not be monotone, and the feasible set can have an upper limit. The paper therefore defines the policy objects directly. The feasible fee set is
\begin{equation}
\mathcal{P}(\bar{S}) = \{\,p \ge 0 : S(p) \le \bar{S}\,\},
\end{equation}
the minimum fee is $p^{*} = \min \mathcal{P}(\bar{S})$, and three gaps are reported separately: the signed gap $p^{*} - \lambda$, the \textbf{required premium} $\tau^{*} = \max\{0,\; p^{*} - \lambda\}$, and the observed gap $p_{\text{obs}} - \lambda$ for a posted tariff. If $\mathcal{P}$ is empty, the answer is ``no feasible fee'', which calls for capacity or a shorter free time, not a higher fee.

A minimum fee meeting one target is not automatically a maximum defensible fee. Between $p^{*}$ and $\bar{p}$, a higher fee still buys fluidity beyond the target. The screen proposed in Section~\ref{sec:implications} therefore asks the billing party to name the target and the value of further gains. Under a policy of the lowest fee that meets a stated service standard, $p^{*}$ is the benchmark.

\subsection{Who pays and who acts}

The billed party, the merchant and the trucking firm that dispatches the move may differ. Let $\rho \in [0,1]$ be the share of each additional day's fee that the party deciding the move expects to bear after reimbursement. Its effective price is $\rho p$, so actionable dwell becomes $\max\{F, d_{\min}, g(\rho p)\}$.

Pass-through is assumed to affect only the actionable-day decision: the dispatcher decides when to move the box, while precaution against blocked delay stays with the merchant. Suppose, as in Section~\ref{sec:numerical}, that the dwell shock shifts location only, so the target holds exactly when mean dwell is at most some level $\bar{\mu}$.

\begin{corollary}[Pass-through depends on how blocked days are paid]\label{cor:passthrough}
\begin{enumerate}[(a)]
\item \emph{Independent blocked-day payments.} If the blocked-day payment does not depend on $p$ over the relevant range of fees (stop-the-clock; a fixed charge or a fund once $p$ exceeds the charge, since blocked-day charges cannot exceed the tariff), mean blocked delay does not depend on $p$. If $p^{*}$ is interior at full pass-through, the minimum posted fee at pass-through $\rho > 0$ is $p^{*}/\rho$. At $\rho = 0$ no fee affects the move.
\item \emph{Linked blocked-day payments.} Let mean blocked delay $B(p) = \mathbb{E}[D_u](p)$ be non-decreasing in $p$ on a range of fees. This holds when $C \ge M$, for an uncapped link $q = \alpha p$ while $\alpha p \le \lambda$, and for a link capped at $\lambda$ at all fees. Let actionable dwell depend on the effective price $\rho p$, and let $P_1$ be the feasible set at full pass-through. On that range:
\begin{enumerate}[(i)]
\item every fee $p$ that meets the target at pass-through $\rho$ has $\rho p \in P_1$, so the minimum fee is at least $p^{*}(1)/\rho$;
\item every such fee satisfies $B(p) + d_{\text{floor}} \le \bar{\mu}$, so it is at most $U = \sup\{p : B(p) + d_{\text{floor}} \le \bar{\mu}\}$, which does not depend on $\rho$;
\item the feasible set therefore lies in $[p^{*}(1)/\rho,\; U]$ and is empty whenever $\rho < p^{*}(1)/U$;
\item if, in addition, $B(p) = b_0 + bp$ with $b = \alpha(C - M) > 0$ and $b_0 = D_0 - Mh - C\lambda$, $\alpha U \le \lambda$, $g(x) = A/x$ and $bU \le d_{\text{floor}}$, the feasible set at or below $U$ is non-empty exactly when $\rho \ge \rho_c$, and at $\rho = \rho_c$ it is the single fee $p = U$, where
\begin{equation}
\rho_c = \frac{A}{U\,d_{\text{floor}}} = \frac{A\,b}{d_{\text{floor}}\,(\bar{\mu} - b_0 - d_{\text{floor}})}.
\end{equation}
\end{enumerate}
\item Below $\rho_c$, any fee meeting the target lies above $\lambda/\alpha$. Under an unrestricted link such fees charge merchants more than $\lambda$ per blocked day (Remark~\ref{rem:efficiency}). Under a link capped at $\lambda$ they exist only if $D_0 - M(\lambda + h) + d_{\text{floor}} \le \bar{\mu}$, which fails at the Section~\ref{sec:numerical} baseline.
\end{enumerate}
\end{corollary}

\begin{pf}
(a)~With $\mathbb{E}[D_u]$ fixed, the target depends on $p$ only through $g(\rho p)$, so it is met at $p$ with pass-through $\rho$ exactly when it is met at $\rho p$ with full pass-through.
(b)(i)~Write $\mu_\rho(p) = B(p) + \max\{d_{\text{floor}}, g(\rho p)\}$. Because $\rho p \le p$ and $B$ is non-decreasing, $\mu_\rho(p) \ge B(\rho p) + \max\{d_{\text{floor}}, g(\rho p)\} = \mu_1(\rho p)$, so $\mu_\rho(p) \le \bar{\mu}$ implies $\mu_1(\rho p) \le \bar{\mu}$.
(ii)~Actionable dwell is at least $d_{\text{floor}}$.
(iii)~Follows from (i) and (ii).
(iv)~On $[0, U]$, where $A/(\rho p) \ge d_{\text{floor}}$ the slope of $\mu_\rho$ is $b - A/(\rho p^{2}) \le b - d_{\text{floor}}/p \le b - d_{\text{floor}}/U \le 0$; where actionable dwell is at its floor, $\mu_\rho$ increases. Its minimum on $[0, U]$ is therefore at $\tilde{p} = \min\{U, A/(\rho d_{\text{floor}})\}$. If $A/(\rho d_{\text{floor}}) \le U$, then $\mu_\rho(\tilde{p}) = b_0 + b\tilde{p} + d_{\text{floor}} \le b_0 + bU + d_{\text{floor}} = \bar{\mu}$ and the set is non-empty. At $\rho = \rho_c$, $\tilde{p} = U$ and the inequality holds with equality; every other fee in $[0, U]$ gives $\mu_\rho > \bar{\mu}$, because $\mu_\rho$ is strictly decreasing below $\tilde{p}$ where $A/(\rho p) > d_{\text{floor}}$, so the set is $\{U\}$. Otherwise the minimum is $\mu_\rho(U) = \bar{\mu} - d_{\text{floor}} + A/(\rho U) > \bar{\mu}$. Substituting $U = (\bar{\mu} - b_0 - d_{\text{floor}})/b$ gives the second form of $\rho_c$.
(c)~Fees between $U$ and $\lambda/\alpha$ fail by (ii); beyond $\lambda/\alpha$, Remark~\ref{rem:efficiency} applies.\end{pf}

At the Section~\ref{sec:numerical} baseline, $p^{*}(1)/U = 28.85/60 = 0.48$ is the general sufficient bound from (iii), and the conditions of (iv) hold ($bU = 0.9 \le 3$ and $\alpha U = 15 \le 20$), giving the exact threshold $\rho_c = 100/(60 \times 3) = 0.556$.

The interaction is a policy point in its own right. When the party moving the box bears only part of the fee, raising the posted tariff to compensate also raises the carrier's blocked-day receipts under a linked rule, which weakens its prevention. Weak pass-through and a linked blocked-day charge together can leave no fee that meets the target without charging merchants more than $\lambda$ on blocked days. Blocked-day charges remain transfers for the actionable decision whatever $\rho$ is.

An invoice therefore cannot by itself establish who could act. The model requires, for each charged day, who booked the slot, whether a usable slot existed, and who bore the marginal fee.

\begin{figure}[pos=H]
  \centering
  \includegraphics[width=\textwidth]{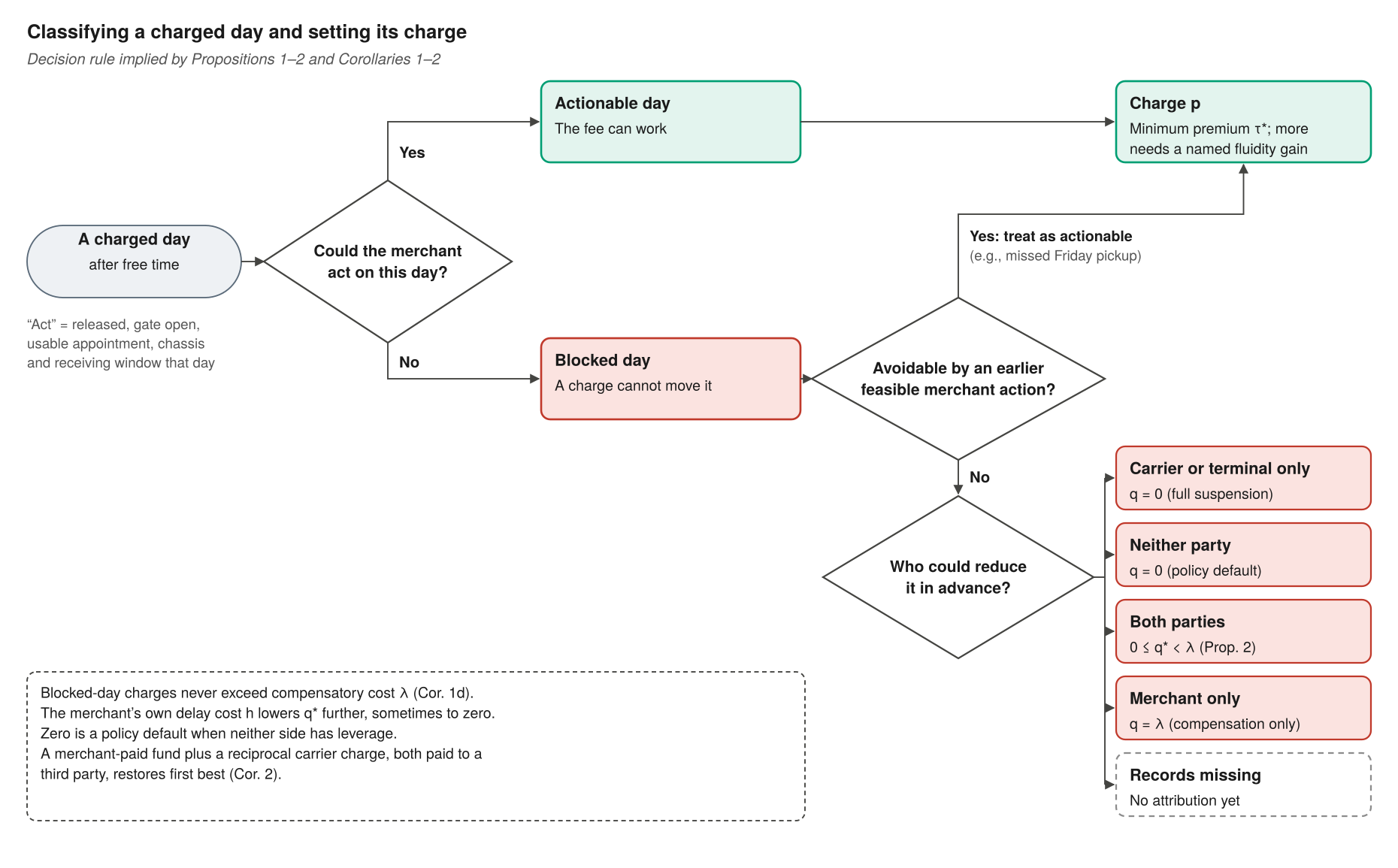}
  \caption{Classifying a charged day and setting its charge. A day the merchant could act on is actionable; the minimum premium $\tau^{*}$ is what the target requires, and any higher premium must be justified by a further, named fluidity gain. A blocked day that an earlier feasible action would have avoided is treated as actionable. Otherwise the charge depends on who could have reduced the delay in advance and never exceeds $\lambda$. Missing records lead to no attribution.}\label{fig:fig3}
\end{figure}

Figure~\ref{fig:fig3} combines these results into a decision rule for a single charged day.

\section{Measuring Compensatory Cost}\label{sec:cost}

\subsection{Three quantities}

Three quantities are often conflated. \textbf{Box value} is the saving from one more available container at a location and time. \textbf{Delay cost} is the change in optimized cost when the same return moves from one day to a later one. \textbf{Terminal cost} is the incremental cost of yard occupancy, which rises with yard density because of rehandling \citep{Huynh2008}. For detention, compensatory cost is the delay cost. For demurrage it is the delay cost plus terminal cost, with the party bearing each identified so that nothing is counted twice:
\begin{equation}
\lambda^{det}_{jt} = \Delta_{jt}, \qquad \lambda^{dem}_{jt} = \Delta_{jt} + c^{y}_{jt}(u_{jt}),
\end{equation}
where $u_{jt}$ is yard utilization.

\subsection{Delay cost as a finite difference}\label{sec:repositioning}

Let $C(R)$ be a carrier's optimal empty-repositioning cost given the vector $R$ of merchant returns by port $j$ and day $t$. The repositioning problem is
\begin{equation}
\min_{x,\,y,\,z,\,u} \; \sum_{t}\sum_{(j,j')} c^{rep}_{jj't}\,x_{jj't} + \sum_{t}\sum_{j} \left(c^{lease}_{jt}\,y_{jt} + c^{hold}_{jt}\,z_{jt} + \pi^{net}_{jt}\,u_{jt}\right)
\end{equation}
subject to the daily balance at each port,
\begin{equation}
z_{j,t-1} + R_{jt} + \sum_{j'} x_{j'j,\,t-L_{j'j}} + y_{jt} + u_{jt} - \sum_{j'} x_{jj't} - z_{jt} = E_{jt},
\end{equation}
and non-negativity and any lease limits. Here $x$ are empty moves with transit time $L_{j'j}$, $y$ are short-term lease acquisitions, $z$ are idle boxes, $u$ is unmet demand valued at the net contribution of a lost booking $\pi^{net}$, and $E$ is demand for empties. The delay cost of shifting one return from day $t$ to day $t+1$ is
\begin{equation}
\Delta_{jt} = C(R - e_{jt} + e_{j,t+1}) - C(R),
\end{equation}
where $e_{jt}$ is a unit vector. Locally, $\Delta_{jt}$ approximates the difference between the dual values of the balance constraints on the two days, not the level of either. Under an unrestricted short-term lease option, the dual value of a box cannot exceed the cost of leasing one. In surplus it is zero. The lease cost is therefore an \textbf{upper} limit on box value when leasing is available, not a lower one. The relevant lease cost is that of acquiring one box for the period it is needed, including pickup logistics, not a long-term lease per diem. When leasing is unavailable, box value can rise to the net contribution of a lost booking. Gross freight revenue divided by voyage days \citep{Kolacz2024} overstates that contribution. It is used below as an upper scenario, not a bound.

\subsection{A worked example}

Table~\ref{tbl:repositioning} solves the repositioning problem for one port over three days.

\begin{table}[pos=H]
\caption{Delay cost versus box value in a three-day repositioning problem.}\label{tbl:repositioning}
\footnotesize
\begin{tabularx}{\textwidth}{@{}Yrrrrr@{}}
\toprule
Case & \shortstack[r]{Cost, return\\on day 1} & \shortstack[r]{Cost, return\\on day 2} & \shortstack[r]{Delay cost\\(finite diff.)} & \shortstack[r]{Box value,\\day 1 / day 2} & \shortstack[r]{Difference\\of values} \\
\midrule
Balanced; short-term lease available at \$18 & \$0.00 & \$18.00 & \$18.00 & \$18.00 / \$0.00 & \$18.00 \\
Surplus of empties & \$0.00 & \$0.00 & \$0.00 & \$0.00 / \$0.00 & \$0.00 \\
Boxes needed on day 3; lease available & \$18.00 & \$18.00 & \$0.00 & \$18.00 / \$18.00 & \$0.00 \\
Shortage; no lease; lost booking worth \$40 net & \$0.00 & \$40.00 & \$40.00 & \$40.00 / \$0.00 & \$40.00 \\
\bottomrule
\end{tabularx}
\end{table}

The third row shows why the level of a dual value is the wrong measure. A box is worth \$18 on either day, but delaying its return costs nothing, because the box is not needed until day~3. Charging \$18 per day on the strength of the level would be wrong. At balanced points the dual is not unique, so the finite difference should be computed directly rather than read from a solver's dual.

\subsection{Yard cost and incidence}

If a late return also adds \$4 of yard cost in the first case of Table~\ref{tbl:repositioning}, the social demurrage benchmark is \$22 per day. A carrier that receives a \$22 charge but bears only the \$18 equipment cost does not face the \$22 private cost assumed in its best response in Section~\ref{sec:blocked}. In applications, the contract must establish who bears each component before the social benchmark is used as a party's private cost.

\subsection{What published figures can and cannot show}

Published figures can show the scale of the question but cannot supply a matched benchmark (Table~\ref{tbl:published}).

\begin{table}[pos=H]
\caption{Published tariffs against cost scenarios (not matched by market, year or container type).}\label{tbl:published}
\footnotesize
\begin{tabularx}{\textwidth}{@{}YllYY@{}}
\toprule
Setting & Tariff $p$ per day & 25\% of $p$ & Cost scenario & Implication under Sections~\ref{sec:blocked}--\ref{sec:linked} \\
\midrule
U.S.\ terminal tariff, merchant haulage, 2015--16 (days 1--4 / 5--9 / 10+) & \$164 / \$214 / \$374 & \$41.00 / \$53.50 / \$93.50 & Long-term dry-box lease per diem \$0.40--\$0.80 (2017); short-term acquisition and yard cost not reported & Unless delay plus yard cost exceeds \$41 per day, a 25\% charge is above the efficient blocked-day charge, and a carrier receiving it has no fee-based reason to prevent blocked days \\
Hapag-Lloyd import demurrage, Far East--North Europe, 2023 (tiers 1 / 2 / 3) & \euro{}65 / \euro{}95 / \euro{}115 & \euro{}16.25 / \euro{}23.75 / \euro{}28.75 & Gross freight earnings per box-day \euro{}36.06--\euro{}49.42 (upper scenario) & If delay cost were near the upper scenario, a 25\% link would place the carrier in the region of Proposition~\ref{prop:linked}(i), where a higher tariff can lengthen blocked delay \\
\bottomrule
\end{tabularx}
\par\medskip
\noindent\scriptsize Sources: \citet{Coalition2016}; \citet{Storms2023}, citing Drewry (2017); \citet{Kolacz2024}, with the upper scenario computed as their five-day accumulated opportunity cost divided by five.
\end{table}

The ratios of 25\% of the U.S.\ tariff to the long-term lease per diem (about 51 to 234) are ratios to a selected price, not multiples of compensatory cost. A long-term per diem is neither the delay cost nor the short-term acquisition cost, and the table omits yard cost. The table shows only that conclusions turn on the measurement of $\lambda$. A matched calculation needs one lane, one direction, one year and one container type, with the repositioning problem of Section~\ref{sec:repositioning} solved on published volumes and imbalances.

\citet{Kolacz2024}'s appendix illustrates how the benchmark moves over the cycle. In 2021 their 20-day opportunity-cost figure was about \euro{}7,700 against demurrage of about \euro{}1,460, while in 2023 accumulated demurrage exceeded it after about ten days. European case law also caps total recoverable compensation for equipment loss at the container's replacement value \citep{CLECAT2020}. That cap concerns compensation for loss of the box, not the incentive component of a charge, and is not used in the fee design below.

\section{Validation Plan}\label{sec:validation}

The numerical study in Section~\ref{sec:numerical} uses assumed behavioral parameters. This section specifies how the actionable-day response would be validated. The plan is prospective; no data have been analyzed.

\subsection{Primary design: weekend accrual}

Under calendar-day accrual, a container not retrieved by the last gate day before a weekend incurs charges for the weekend. In California, state law prevents demurrage from accruing on non-working days \citep{FMC2015}, and some terminal tariffs elsewhere also exclude weekends \citep{Coalition2016}.

\begin{itemize}
\item \textbf{Population.} Import containers that are released, not under hold, and whose free time ends within two gate days before a weekend, including containers that never receive an invoice.
\item \textbf{Estimand.} The change in the probability of pickup by the last open gate before the weekend caused by weekend accrual, and the change in total dwell.
\item \textbf{Comparison.} Preferably a within-terminal change in accrual rules, with traffic unaffected by the change as a comparison group. A cross-state comparison is a fallback, because gate calendars, appointment systems and carrier mix differ across states.
\item \textbf{Checks.} Verify effective tariffs and actual gate calendars by terminal and date. Test balance in expiry timing, run placebo tests on non-weekend expiry days, and confirm that the identifying variation survives fixed effects. Free time is negotiated, so expiry weekday is not assumed random. Record expected charges at decision time separately from later waivers.
\item \textbf{Inference.} Cluster at the level of the rule change and report the number of independent changes; with few clusters, use methods suited to few clusters.
\item \textbf{What it identifies.} The local response of actionable dwell to a notch in charges. It does not identify $M$ or $C$.
\end{itemize}

\subsection{Secondary design: tier steps}

Published tariffs step up after fixed numbers of days; one New York--New Jersey terminal charged \$164, \$214 and \$374 per day for days 1--4, 5--9 and 10 or more \citep{Coalition2016}. Containers still present at later tiers are a selected group, and dwell is measured in whole days, so excess pickups before a step are not converted into an elasticity. Instead the design estimates daily pickup hazards among containers still present, with shifted-cutoff placebos and results excluding closure days. Bunching alone does not identify a response elasticity without restrictions on unobserved heterogeneity \citep{Blomquist2017}.

\subsection{Data, outcomes and displacement}

Table~\ref{tbl:data} summarizes the data sources and their current availability.

\begin{table}[pos=H]
\caption{Data sources for the validation plan.}\label{tbl:data}
\footnotesize
\begin{tabularx}{\textwidth}{@{}YYY@{}}
\toprule
Source & Content & Status \\
\midrule
Published carrier and terminal tariffs & Free time, accrual basis, tier rates by date & Publicly retrievable \\
Port dwell statistics & Aggregate dwell, aging cargo & Publicly retrievable \\
Container milestones & Discharge, release, holds, appointments offered, gate-out, empty return & Requires a data partnership; not obtained \\
Invoices under the 2024 rule & Availability and free-time dates, rates, totals, waivers & Requires a data partnership; not obtained \\
Contract terms & Who books, who pays, reimbursement & Requires a data partnership; not obtained \\
Lane volumes, imbalances, lease costs & Inputs to Section~\ref{sec:cost} & Published and commercial sources \\
\bottomrule
\end{tabularx}
\end{table}

No data from the author's employer are used. The primary outcome is the share of eligible containers whose total dwell exceeds $k$ days, measured from the availability timestamp, with censoring at a stated date. The capacity outcome is completed moves per gate day. Because earlier pickups may displace other customers' appointments or move queues to warehouses and empty-return depots, the validation also tracks appointment backlog and empty-return dwell. Additional designs (hold events, the 2024 invoicing rule, merchant versus carrier haulage) and their limits are listed in Appendix~\ref{app:validation}.

\section{Numerical Study}\label{sec:numerical}

\subsection{Design}

The study applies Sections~\ref{sec:model}--\ref{sec:cost} to a synthetic import-demurrage baseline. All parameters are assumed for illustration; none is an estimate. Table~\ref{tbl:params} lists them. Each comparison changes one element and holds the others at baseline.

\begin{table}[pos=H]
\caption{Parameters of the numerical study (also in Supplementary Data~S1, sheet \texttt{Parameters}; Tables~\ref{tbl:regimes}--\ref{tbl:detention} are on sheet \texttt{Results}).}\label{tbl:params}
\footnotesize
\begin{tabularx}{\textwidth}{@{}lYlrlY@{}}
\toprule
Symbol & Meaning & Unit & Baseline & Values tested & Role \\
\midrule
$\lambda$ & Compensatory cost & \$ per day & 20 & --- & Within the \$0--\$40 range of Table~\ref{tbl:repositioning} \\
$h$ & Merchant's own cost of a blocked day & \$ per day & 10 & 0, 5 (Table~\ref{tbl:holds}) & Prevention incentive \\
$D_0$ & Mean blocked days with no prevention incentive & days & 4.0 & 4.6 & Blocked-delay level \\
$M$, $C$ & Merchant and carrier leverage & days per \$/day & 0.02, 0.08 & $C = 0.12, 0.16$ & Carrier-dominant baseline \\
$F$, $d_{\min}$ & Free time, operational floor & days & 2, 3 & 4.5 each & Floor on actionable dwell \\
$A$ & Actionable response, $g(p) = A/(\rho p)$ & \$$\cdot$days & 100 & 60, 80, 120 & Responsiveness \\
$\rho$ & Pass-through to the dispatcher & share & 1 & 0, 0.25, 0.5, 0.6, 0.75 & Incidence \\
$\varepsilon$ & Dwell shock & days & Uniform on $[-1.5, 1.5]$ & --- & Location shift; observed dwell is at least $d_{\text{floor}}$ \\
$k$, $\bar{S}$ & Threshold and target & days, share & 7, 20\% & --- & Service standard \\
\bottomrule
\end{tabularx}
\end{table}

Observed total dwell is $D = \max\{d_{\text{floor}},\; \mu(p) + \varepsilon\}$ with $\mu(p) = \mathbb{E}[D_u](p) + d^{*}(p)$, so no container leaves before free time ends or faster than operations allow. Because the threshold $k$ exceeds $d_{\text{floor}}$, the floor does not change the share over $k$: $S(p) = \min\{1, \max\{0, (\mu(p) + 1.5 - 7)/3\}\}$. The tables report $\mu$, the mean before the floor is applied. The target therefore requires $\mu(p) \le 6.1$ days. Feasible sets are found by checking every fee from \$0.01 to \$400.00 in one-cent steps, not by bisection, because linked charges can produce feasible sets made of separate intervals. In the tables, ``and above'' means every fee checked up to \$400.00, the end of the grid. Unless stated otherwise, results assume the party dispatching the move bears the full fee ($\rho = 1$). Supplementary Data~S1 reproduces the results and lets readers rerun the model in Excel with their own values.

Seven blocked-day regimes are compared. \emph{Calendar-linked} charges the tariff on blocked days ($q = p$). \emph{Linked at 25\%} charges $q = 0.25p$, the advisory ceiling applied as a fixed share. \emph{Linked at 25\%, capped at $\lambda$} charges $q = \min\{0.25p, \lambda\}$, consistent with Corollary~\ref{cor:regulatory}(d). \emph{Stop-the-clock} charges nothing ($q = 0$), which is also the efficient budget-balanced charge at baseline because $q^{\circ} = (0.02 \times 20 - 0.08 \times 10)/0.10 = -4 < 0$. \emph{Fixed \$5} charges a constant equal to the 25\% rule at $p = \lambda$. \emph{Fund} has the merchant pay $\lambda$ into a fund, or the tariff if lower, because blocked-day charges cannot exceed the tariff. \emph{Fund plus reciprocal} adds a carrier charge of $h$ per blocked day, paid into the same fund. Where both parties' best responses would remove more than all expected blocked delay, the least-cost pair of efforts that removes it exactly is used (Section~\ref{sec:blocked}).

\subsection{Policy comparison}

Table~\ref{tbl:regimes} compares the seven regimes at the baseline.

\begin{table}[pos=H]
\caption{Fees meeting the target under each blocked-day regime (baseline).}\label{tbl:regimes}
\scriptsize
\setlength{\tabcolsep}{3pt}
\begin{tabularx}{\textwidth}{@{}Y Y r r r r r r r@{}}
\toprule
Blocked-day regime & Fees meeting the target & \shortstack[r]{Min.\\fee $p^{*}$} & \shortstack[r]{Signed\\gap} & \shortstack[r]{Req.\\prem.} & \shortstack[r]{$>7$d at\\$p=\lambda$} & \shortstack[r]{$>7$d at\\\$164} & \shortstack[r]{Blocked\\d at \$164} & \shortstack[r]{Res.\ cost\\at \$164} \\
\midrule
Calendar-linked ($q = p$) & \$35.00 and above & \$35.00 & $+15.00$ & \$15.00 & 96.7\% & 0.0\% & 0.52 & \$318.36 \\
Linked at 25\% & \$28.85--\$60.00 and \$140.00 and above & \$28.85 & $+8.85$ & \$8.85 & 66.7\% & 16.0\% & 2.98 & \$115.41 \\
Linked at 25\%, capped at $\lambda$ & \$28.85--\$60.00 & \$28.85 & $+8.85$ & \$8.85 & 66.7\% & 30.0\% & 3.40 & \$111.00 \\
Stop-the-clock ($q = 0$) & \$25.65 and above & \$25.65 & $+5.65$ & \$5.65 & 56.7\% & 0.0\% & 2.20 & \$83.00 \\
Fixed \$5 & \$27.78 and above & \$27.78 & $+7.78$ & \$7.78 & 66.7\% & 0.0\% & 2.50 & \$86.25 \\
Fund (merchant pays $\lambda$) & \$23.26 and above & \$23.26 & $+3.26$ & \$3.26 & 43.3\% & 0.0\% & 1.80 & \$79.00 \\
Fund plus reciprocal & \$19.64 and above & \$19.64 & $-0.36$ & \$0.00 & 16.7\% & 0.0\% & 1.00 & \$75.00 \\
\bottomrule
\end{tabularx}
\end{table}

Blocked-day charges on the merchant are limited to the tariff, so below $p = \lambda$ the fund collects only $p$ and merchant precaution falls short of first best. The fund-plus-reciprocal regime meets the target from \$19.64, but supports first-best prevention only from \$20.00 (Corollary~\ref{cor:fund}).

Four findings stand out. First, cost-only pricing misses the target in every regime except the first-best one. Second, how blocked days are paid changes the required premium from zero to \$15 per day, a wider range than the assumed uncertainty in responsiveness produces (\$5.65 to \$10.77 under stop-the-clock); only partial pass-through moves it more (Table~\ref{tbl:passthrough}). Third, calendar-day accrual meets the target at a \$164 tariff only by loading all prevention onto merchants. Its blocked-delay resource cost is \$318 per container, against \$75 at first best, because the carrier has no fee-based reason to prevent blocked days (Proposition~\ref{prop:linked}(ii)). Fourth, the unrestricted 25\% link meets the target again from \$140, but only because merchants then pay more than $\lambda$ per blocked day (Remark~\ref{rem:efficiency}). Capped at $\lambda$, the same rule meets the target only between \$28.85 and \$60.00, and at a \$164 tariff 30\% of containers exceed 7 days.

\subsection{Fee response, robustness and saturation}

Table~\ref{tbl:stc} traces the share of containers above 7 days as the fee rises under stop-the-clock.

\begin{table}[pos=H]
\caption{Stop-the-clock: share over 7 days at selected fees.}\label{tbl:stc}
\footnotesize
\begin{tabular*}{\tblwidth}{@{}RRRRR@{}}
\toprule
Daily fee & Actionable days ($A = 100$) & Mean total dwell & Share over 7 days, nominal & Worst case, $A \in [80, 120]$ \\
\midrule
\$20.00 & 5.00 & 7.20 & 56.7\% & 90.0\% \\
\$25.65 & 3.90 & 6.10 & 20.0\% & 45.9\% \\
\$30.77 & 3.25 & 5.45 & 0.0\% & 20.0\% \\
\$33.34 & 3.00 & 5.20 & 0.0\% & 10.0\% \\
\$40.00 & 3.00 & 5.20 & 0.0\% & 0.0\% \\
\bottomrule
\end{tabular*}
\end{table}

\begin{figure}[pos=htbp]
  \centering
  \includegraphics[width=\textwidth]{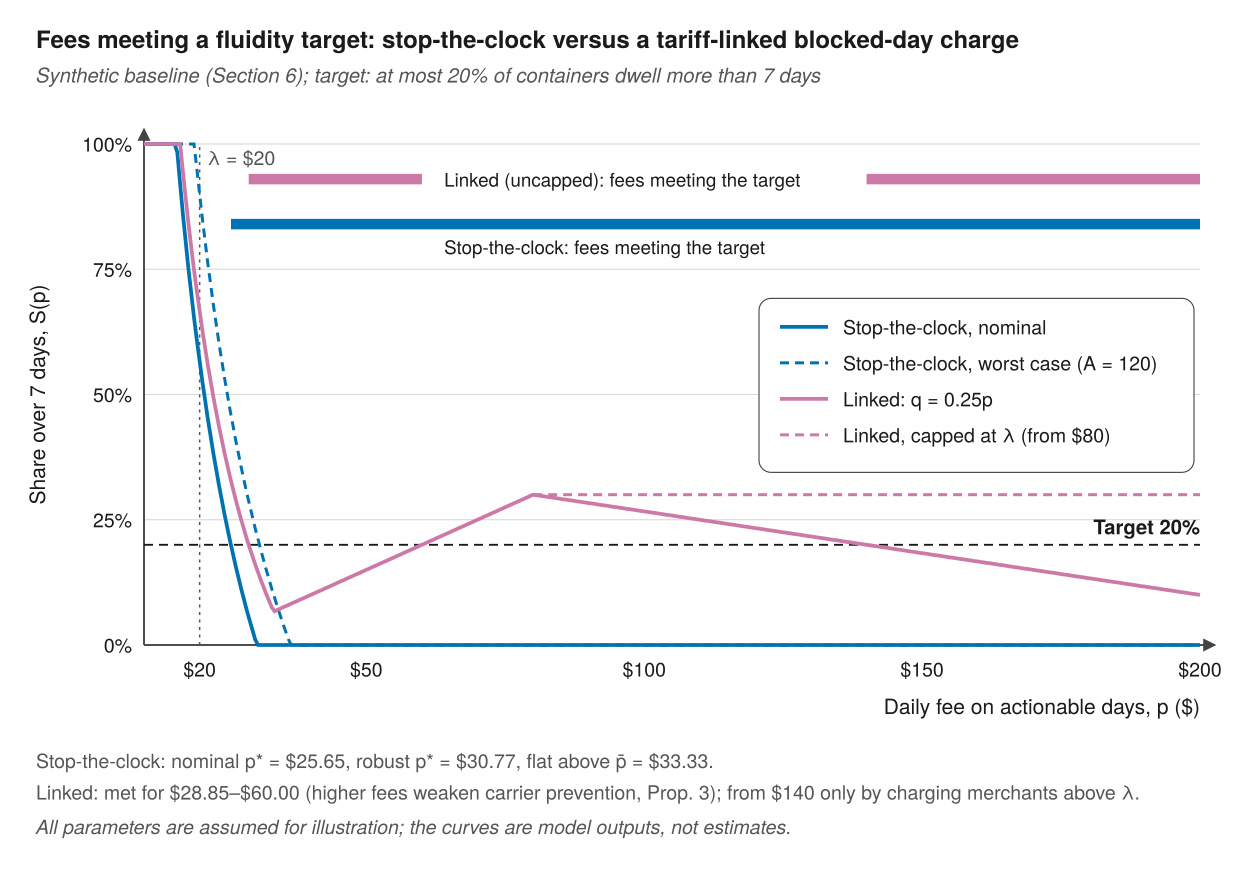}
  \caption{Share of containers over seven days against the daily fee, from the numerical study. Under stop-the-clock the share falls to zero and then stays flat. Under a 25\% linked charge it falls, then rises between \$33 and \$80 as the carrier's prevention weakens, then falls again once merchants pay more than $\lambda$ per blocked day. Capped at $\lambda$ (dashed), the linked charge stays at 30\% above \$80. The bars mark the fees meeting the target. All parameters are assumed. Data: Supplementary Data~S1, sheet \texttt{Fee\_Grid}.}\label{fig:fig2}
\end{figure}

The nominal minimum is \$25.65, a required premium of \$5.65. Across the assumed range of responsiveness the robust minimum is \$30.77, a premium of \$10.77. Actionable dwell reaches its floor at \$33.33 under nominal responsiveness (\$40.00 at $A = 120$); above that, the share is flat. Figure~\ref{fig:fig2} plots the curves. Because $A$ is varied over an assumed range, the robust fee is a scenario result, not a confidence interval.

\subsection{Linked charges and upper limits}

Table~\ref{tbl:linked} isolates the effect of the link by holding the blocked-day payment at its value when the fee is \$20.

\begin{table}[pos=H]
\caption{Linked versus fixed blocked-day payment.}\label{tbl:linked}
\footnotesize
\begin{tabular*}{\tblwidth}{@{}RRRRR@{}}
\toprule
Daily fee & Linked ($q = 0.25p$): mean blocked days & Linked: share over 7 days & Fixed ($q = \$5$): mean blocked days & Fixed: share over 7 days \\
\midrule
\$20.00 & 2.50 & 66.7\% & 2.50 & 66.7\% \\
\$40.00 & 2.80 & 10.0\% & 2.50 & 0.0\% \\
\$60.00 & 3.10 & 20.0\% & 2.50 & 0.0\% \\
\$80.00 & 3.40 & 30.0\% & 2.50 & 0.0\% \\
\$120.00 & 3.20 & 23.3\% & 2.50 & 0.0\% \\
\$164.00 & 2.98 & 16.0\% & 2.50 & 0.0\% \\
\bottomrule
\end{tabular*}
\end{table}

The two policies agree at \$20 and differ only in how the blocked-day payment moves with the tariff. Under the link, mean blocked days rise from 2.50 to 3.40 as the fee rises to \$80, the point where the carrier's payment reaches $\lambda$. Between \$40 and \$80 the share above 7 days rises from 10\% to 30\%. Above \$80 the carrier supplies no extra capacity, and only rising merchant precaution brings the share down again. The upper limit of \$60.00 in Table~\ref{tbl:regimes} is the fee at which this reversal breaks the target.

Table~\ref{tbl:robust} repeats the calculation across three scenarios for responsiveness and blocked delay.

\begin{table}[pos=H]
\caption{Robust feasible sets across three scenarios.}\label{tbl:robust}
\footnotesize
\begin{tabularx}{\textwidth}{@{}llYYY@{}}
\toprule
Regime & Scenario & Fees meeting the target & Common to all three & Common, if tariffs may not exceed \$200/day \\
\midrule
Stop-the-clock & $A = 80$ & \$20.52 and above & \$36.37 and above & \$36.37--\$200.00 \\
 & $A = 120$ & \$30.77 and above & & \\
 & $A = 120$, $D_0 = 4.6$ & \$36.37 and above & & \\
Linked at 25\% & $A = 80$ & \$22.46--\$60.00 and \$140.00 and above & \$260.00 and above & None \\
 & $A = 120$ & \$35.67--\$60.00 and \$140.00 and above & & \\
 & $A = 120$, $D_0 = 4.6$ & \$260.00 and above & & \\
Linked at 25\%, capped at $\lambda$ & $A = 80$ & \$22.46--\$60.00 & None & None \\
 & $A = 120$ & \$35.67--\$60.00 & & \\
 & $A = 120$, $D_0 = 4.6$ & None & & \\
\bottomrule
\end{tabularx}
\end{table}

Under stop-the-clock, robustness costs a higher minimum fee but nothing else. Under the unrestricted link, the lower interval disappears when blocked delay is longer, so the only fees robust to all three scenarios are \$260.00 per day and above. Those fees work by charging merchants well above $\lambda$ on blocked days and pushing all prevention onto them. Once the link is capped at $\lambda$, as Corollary~\ref{cor:regulatory}(d) requires, no fee meets the target in the scenario with weaker response and longer blocked delay, so no fee is robust. Before recommending a tariff increase, a regulator facing this pattern should test an independent blocked-day payment or a capacity change.

\subsection{Cases with no feasible fee}

Table~\ref{tbl:infeasible} shows when no fee works and what restores feasibility.

\begin{table}[pos=H]
\caption{Stop-the-clock: floors and remedies.}\label{tbl:infeasible}
\footnotesize
\begin{tabularx}{\textwidth}{@{}YrYY@{}}
\toprule
Case & Floor on mean total dwell (days) & Fees meeting the target & Required premium \\
\midrule
Baseline ($F = 2$, $d_{\min} = 3$) & 5.20 & \$25.65 and above & \$5.65 \\
Operational floor $d_{\min} = 4.5$ & 6.70 & None & No feasible fee \\
Free time $F = 4.5$ & 6.70 & None & No feasible fee \\
$d_{\min} = 4.5$, plus terminal capacity that cuts mean blocked days from 2.20 to 1.40 & 5.90 & \$21.28 and above & \$1.28 \\
Weaker response, $A = 60$ & 5.20 & \$15.39 and above & \$0.00 (signed gap $-\$4.61$) \\
\bottomrule
\end{tabularx}
\end{table}

When the operational floor or free time reaches 4.5 days, no fee meets the target, because the target requires mean dwell of at most 6.1 days. Added terminal capacity restores feasibility at a fee just above cost. Long free time has the same effect as a binding operational constraint: the fee cannot act on days that are free. When merchants respond strongly enough, the minimum fee is below cost, and the signed gap is reported separately from the zero premium.

\subsection{Pass-through and payment design}

Table~\ref{tbl:passthrough} varies the share of the fee borne by the party dispatching the move, under independent and linked blocked-day payments.

\begin{table}[pos=H]
\caption{Minimum posted fee by pass-through share.}\label{tbl:passthrough}
\footnotesize
\begin{tabularx}{\textwidth}{@{}rrrYY@{}}
\toprule
Share borne by dispatcher, $\rho$ & Stop-the-clock: min.\ fee & Proportional benchmark $p^{*}(1)/\rho$ & Linked at 25\%: fees meeting the target & Linked at 25\%, capped at $\lambda$: fees meeting the target \\
\midrule
1.00 & \$25.65 & \$25.65 & \$28.85--\$60.00 and \$140.00 and above & \$28.85--\$60.00 \\
0.75 & \$34.19 & \$34.20 & \$40.50--\$60.00 and \$140.00 and above & \$40.50--\$60.00 \\
0.60 & \$42.74 & \$42.75 & \$53.92--\$60.00 and \$140.00 and above & \$53.92--\$60.00 \\
0.50 & \$51.29 & \$51.30 & \$140.00 and above & None \\
0.25 & \$102.57 & \$102.60 & \$140.00 and above & None \\
0.00 & No feasible fee & --- & None & None \\
\bottomrule
\end{tabularx}
\end{table}

Under stop-the-clock the minimum posted fee scales with $1/\rho$, as Corollary~\ref{cor:passthrough}(a) states; the one-cent differences come from rounding to the fee grid. Under the 25\% link it does not. At three-quarters pass-through the lower limit rises from \$28.85 to \$40.50, more than the \$38.47 that proportional scaling would give. The upper limit stays at \$60.00, so the interval narrows. Corollary~\ref{cor:passthrough}(b)(iv) gives the critical share as $\rho_c = 0.556$, and the cent-grid search agrees: between 0.56 and 0.55 the lower interval disappears. At half pass-through the unrestricted link meets the target only from \$140, where merchants pay more than $\lambda$ per blocked day, and the capped link not at all. A high posted tariff may therefore be needed only because the incentive does not reach the party deciding the move, and under a linked rule even a high tariff may fail. In both cases, changing the reimbursement contract or the blocked-day payment may be a cheaper remedy than raising the fee; the model does not price those changes.

\subsection{Blocked-day charges by hold type}\label{sec:holds}

Table~\ref{tbl:holds} applies Proposition~\ref{prop:blocked} and Corollary~\ref{cor:fund} to five hold types.

\begin{table}[pos=H]
\caption{Efficient blocked-day charge by hold type ($\lambda = \$20$, $p = \$164$, $D_0 = 4$ days).}\label{tbl:holds}
\scriptsize
\setlength{\tabcolsep}{3pt}
\begin{tabularx}{\textwidth}{@{}rYrrrrrrrrr@{}}
\toprule
$h$ & Hold type & $M$ & $C$ & $q^{\circ}$ & $q^{*}$ & $q^{*}/p$ & Days rem.\ at $q^{*}$ & Days rem., FB & Loss vs FB: carrier & Loss: fund \\
\midrule
0 & Random inspection; neither side can shorten it & 0 & 0 & undef. & \$0 (default) & 0.0\% & 0.00 & 0.00 & \$0.00 & \$0.00 \\
0 & Random inspection; terminal can speed release & 0 & 0.05 & \$0.00 & \$0.00 & 0.0\% & 1.00 & 1.00 & \$0.00 & \$0.00 \\
0 & Documentation hold; equal leverage & 0.05 & 0.05 & \$10.00 & \$10.00 & 6.1\% & 1.00 & 2.00 & \$5.00 & \$0.00 \\
0 & Documentation hold; mainly merchant-driven & 0.10 & 0.025 & \$16.00 & \$16.00 & 9.8\% & 1.70 & 2.50 & \$4.00 & \$0.00 \\
0 & Forecast weather closure; only early pickup helps & 0.05 & 0 & \$20.00 & \$20.00 & 12.2\% & 1.00 & 1.00 & \$0.00 & \$0.00 \\
5 & Random inspection; terminal can speed release & 0 & 0.05 & $-\$5.00$ & \$0.00 & 0.0\% & 1.00 & 1.25 & \$0.62 & \$0.62 \\
5 & Documentation hold; equal leverage & 0.05 & 0.05 & \$7.50 & \$7.50 & 4.6\% & 1.25 & 2.50 & \$7.81 & \$0.62 \\
5 & Documentation hold; mainly merchant-driven & 0.10 & 0.025 & \$15.00 & \$15.00 & 9.1\% & 2.12 & 3.12 & \$6.25 & \$0.31 \\
5 & Forecast weather closure; only early pickup helps & 0.05 & 0 & \$20.00 & \$20.00 & 12.2\% & 1.25 & 1.25 & \$0.00 & \$0.00 \\
\bottomrule
\end{tabularx}
\end{table}

The efficient charge never exceeds \$20, so the advisory ceiling of \$41 does not bind in any case. Charging at the ceiling would exceed the efficient charge in every case. The merchant's own delay cost lowers the efficient charge whenever the terminal has leverage. With $h = 5$, paying the merchant's charge into a fund reduces the loss from \$7.81 to \$0.62 per container in the equal-leverage case. A reciprocal carrier charge of $h$, paid into the same fund, would remove the remaining loss, provided the tariff is at least $\lambda$ (Corollary~\ref{cor:fund}).

\subsection{An empty-container detention example}\label{sec:detention}

Detention fits the same framework with different actions. A day is actionable when the empty box is ready, an authorized depot is open and a return slot can be booked and used. It is blocked when the depot refuses returns or no slot is available. The merchant's precaution is devanning promptly and booking slots early; the capacity provider is the depot. Where the carrier controls the depot by contract, the link in Proposition~\ref{prop:linked} between the carrier's receipts and the capacity that prevents blocked days is more direct than for import demurrage. Compensatory cost comes straight from Section~\ref{sec:cost}: a late return costs the short-term lease of a substitute box (\$18 in Table~\ref{tbl:repositioning}) when leasing is available, and the net value of a lost booking (\$40) in a shortage. Table~\ref{tbl:detention} uses these two values with assumed parameters: free detention time 4 days, a 2-day operational minimum (devanning plus the trip), so free time sets the floor at 4 days, 3 mean blocked days with no prevention incentive, merchant and carrier leverage 0.01 and 0.06, a merchant delay cost of \$15 per day (chassis and driver time), response scale 120, and a target that at most 20\% of boxes are returned more than 8 days after they are ready and available in Supplementary Data~S1.

\begin{table}[pos=H]
\caption{Empty-container detention example.}\label{tbl:detention}
\scriptsize
\setlength{\tabcolsep}{3pt}
\begin{tabularx}{\textwidth}{@{}Y r Y r Y r r r@{}}
\toprule
Box market ($\lambda$) & $\rho$ & Blocked-day regime & \shortstack[r]{$>8$d at\\$p=\lambda$} & Fees meeting the target & \shortstack[r]{Min.\\fee} & \shortstack[r]{Signed\\gap} & \shortstack[r]{Req.\\prem.} \\
\midrule
Lease available (\$18) & 1.00 & Stop-the-clock & 64.6\% & \$22.52 and above & \$22.52 & $+4.52$ & \$4.52 \\
Lease available (\$18) & 1.00 & Linked at 25\%, capped at $\lambda$ & 72.1\% & \$23.85 and above & \$23.85 & $+5.85$ & \$5.85 \\
Lease available (\$18) & 1.00 & Calendar-linked & 94.6\% & \$26.58 and above & \$26.58 & $+8.58$ & \$8.58 \\
Lease available (\$18) & 0.50 & Stop-the-clock & 100.0\% & \$45.03 and above & \$45.03 & $+27.03$ & \$27.03 \\
Lease available (\$18) & 0.50 & Linked at 25\%, capped at $\lambda$ & 100.0\% & \$51.17 and above & \$51.17 & $+33.17$ & \$33.17 \\
Lease available (\$18) & 0.50 & Calendar-linked & 100.0\% & \$50.48 and above & \$50.48 & $+32.48$ & \$32.48 \\
Shortage, no lease (\$40) & 1.00 & Stop-the-clock & 0.0\% & \$18.05 and above & \$18.05 & $-21.95$ & \$0.00 \\
Shortage, no lease (\$40) & 1.00 & Linked at 25\%, capped at $\lambda$ & 0.0\% & \$18.71 and above & \$18.71 & $-21.29$ & \$0.00 \\
Shortage, no lease (\$40) & 1.00 & Calendar-linked & 0.0\% & \$21.54 and above & \$21.54 & $-18.46$ & \$0.00 \\
Shortage, no lease (\$40) & 0.50 & Stop-the-clock & 0.0\% & \$36.10 and above & \$36.10 & $-3.90$ & \$0.00 \\
Shortage, no lease (\$40) & 0.50 & Linked at 25\%, capped at $\lambda$ & 15.0\% & \$38.95 and above & \$38.95 & $-1.05$ & \$0.00 \\
Shortage, no lease (\$40) & 0.50 & Calendar-linked & 65.0\% & \$50.48 and above & \$50.48 & $+10.48$ & \$10.48 \\
\bottomrule
\end{tabularx}
\end{table}

The example shows how the answer to the Commission's question moves with the box market. When leasing is available and the trucker bears the full fee, cost-only detention misses the target and a premium of about \$5 to \$9 per day is needed, depending on how blocked days are paid. In a shortage, compensatory cost alone exceeds the fee the target requires, so no premium is needed; only calendar-linked accrual with half pass-through still needs one. Reimbursement contracts that halve the trucker's exposure raise the required fee more than any payment rule does. The fund regimes are omitted here because, with the shortage cost, first-best prevention would remove all expected blocked delay; that is the corner case in which Corollary~\ref{cor:fund}'s formulas do not apply. The capped link has no upper limit in this example because blocked delay at its cap still leaves room for the target (Remark~\ref{rem:efficiency}).

\subsection{Testable implications}

The model yields predictions that the validation plan could falsify: (H1)~weekend accrual raises pickups on the last gate day before a weekend, conditional on a usable slot; (H2)~charges accrued during a hold do not change pickup after release, conditional on hold length; (H3)~where a carrier collects a fixed share of the tariff on blocked days, receives less than its compensatory cost per blocked day and controls the capacity that prevents them, blocked delay that the carrier can prevent lengthens as the tariff rises, while blocked delay that only the merchant can prevent does not lengthen; (H4)~a higher compensatory cost lowers the observed gap at a fixed tariff, while congestion can raise the required fee, so the two must be tested separately; (H5)~the assumed response $g(p) = A/(\rho p)$ has constant interior price elasticity, so, conditional on a usable slot and a blocked-day payment that does not depend on the tariff, lower financial exposure of the party dispatching the move increases the posted fee required to meet the target.

\section{Implications, Implementation and Limitations}\label{sec:implications}

\subsection{Answers to the research questions}

\textbf{RQ1.} The cost attributable to one additional day is the change in optimized repositioning cost from a delayed return, plus incremental yard cost for demurrage. It can be zero when a box is worth a great deal (Table~\ref{tbl:repositioning}). Its upper limit is the cost of a short-term substitute while leasing is available.

\textbf{RQ2.} The fee meeting a target is the smallest element of a feasible set that may have an upper limit and may be empty. In the baseline, with stop-the-clock and full pass-through, the required premium is about \$6 per day nominally and \$11 across the assumed range of responsiveness. It is zero where merchants respond strongly. Where operational floors or free time bind, no fee works.

\textbf{RQ3.} Control and payment change the answer more than responsiveness does. The blocked-day regime moves the required premium from \$0 to \$15 (Table~\ref{tbl:regimes}). Linking blocked-day payments to the tariff can create an upper limit on effective fees when the carrier controls more of the preventable delay. Pass-through and payment design interact: with independent blocked-day payments, halving pass-through doubles the posted fee needed, but with a linked payment capped at $\lambda$ it leaves no feasible fee (Table~\ref{tbl:passthrough}). Fees that meet a target only by charging merchants more than $\lambda$ on blocked days should not be read as justified (Remark~\ref{rem:efficiency}).

\subsection{Who can implement what}

The framework supports evidence and screens, not rate setting. Table~\ref{tbl:recommendations} maps each recommendation to an actor and a basis.

\begin{table}[pos=H]
\caption{Recommendations, implementing actors and basis.}\label{tbl:recommendations}
\footnotesize
\begin{tabularx}{\textwidth}{@{}YYY@{}}
\toprule
Recommendation & Implementing actor & Basis and limits \\
\midrule
Screen charges by day type in complaint proceedings & The Commission, in adjudication & The Incentive Principle and its non-exclusive factors (46 C.F.R.\ \S~545.5). The D.C.\ Circuit upheld an order finding that charges could not be justified as compensation without evidence of the carrier's costs \citep{FMC2026}. The screen is economic evidence, not a numerical safe harbor. \\
No charge, or at most compensatory cost, on blocked days & Carriers and terminals, in tariffs and contracts & The Commission does not set rates. Charges on blocked days above $\lambda$ can be argued as not serving the Incentive Principle case by case. \\
Government-hold charges below the ceiling & Carriers and terminals & The \citet{NSAC2022} ceiling of up to 25\% is advisory. The model implies it is non-binding when 25\% of the tariff exceeds $\lambda$, and that charging at the ceiling is then above the efficient level. \\
Independent blocked-day payment or fund & Port authorities or terminal operators, by tariff or filed agreement & Not created by Commission rule. The San Pedro Bay Container Dwell Fee was to be charged to carriers, so it is not a precedent for a merchant-funded pool. \\
Reciprocal carrier charge for carrier-preventable blocked days & Service contracts, terminal tariffs & Contractual; the Commission has no rate authority. \\
Reference range for compensatory cost & Commission staff or independent researchers & A published lane-and-quarter range would be evidence in proceedings, not a presumption, unless a legal basis is established. \\
Records of usable slots and reimbursement & Billing parties, shippers, truckers & Invoices must carry the fields required by 46 C.F.R.\ Part~541. Usable slots, holds and reimbursement records go beyond those fields and would be requested as evidence. \\
\bottomrule
\end{tabularx}
\end{table}

\subsection{Implementation and evidence}

The screen has three steps: classify each charged day, using availability, hold, appointment and closure records; compare blocked-day charges with a compensatory-cost range; and compare the actionable-day premium with the minimum a stated target requires, asking the billing party to justify any excess by the further fluidity it buys. Invoice fields alone are not enough. An offered appointment may be unusable because of location, equipment eligibility or travel time. A day can be attributed to the merchant only with evidence of notice, a usable slot and the merchant's share of the fee. Where that evidence is missing, the screen returns ``insufficient evidence'', a distinct outcome from ``reasonable'' or ``unreasonable''.

A short note on strategic effects. A published reference range or cap can become a focal point for carriers' posted charges, especially where shippers pay little attention to DnD when choosing a carrier \citep{Gabaix2006}. Experiments with learning algorithms find that an intermediate price option need not make collusion more likely, while the learning design matters a great deal \citep{Meylahn2026}. The paper does not model carrier pricing. It recommends publishing compensatory cost as a range for adjudication rather than as a tariff formula, and monitoring whether posted premiums converge on any published figure.

\subsection{Extensions}

Section~\ref{sec:detention} works through empty-container detention; a calibrated version would need depot-level records of refused returns and slot offers. Export demurrage fits the same structure, with earliest-return-date changes and vessel delays as carrier-controlled blocked delay \citep{FIATA2018}. Free time shorter than a rail or barge round trip pushes cargo onto trucks \citep{Storms2023}, so fee design could be paired with an emissions constraint.

\subsection{Limitations}

The results are only as good as their assumptions. Quadratic prevention costs and linear technology give closed forms; the bound $q^{*} \le \lambda$ survives other convex forms, but the formula does not. Proposition~\ref{prop:linked} needs the recipient of the blocked-day payment to control capacity. Where a terminal supplies slots and a carrier collects the charge, the reversal depends on their contract. Pass-through is assumed to affect only the actionable-day decision; if reimbursement also weakened merchant precaution, linked payments would fare worse still. The behavioral parameters in Section~\ref{sec:numerical} are assumed, so the dollar amounts illustrate the method and should not be read as findings about U.S.\ tariffs. The study holds gate capacity outside the model, so it cannot show whether faster pickups displace other customers. Quasi-linear utility rules out liquidity effects. The validation plan depends on data access that has not been secured, and the weekend design identifies a local response that may not extrapolate to large fee changes.

\section{Conclusion}\label{sec:conclusion}

The Incentive Principle says what DnD charges are for but not how large they may be. This paper supplies a conditional answer. On blocked days, efficient charges never exceed compensatory cost and are zero when only the carrier or terminal can prevent the delay. On actionable days, the required premium is $\max\{0,\, p^{*}-\lambda\}$, where $p^{*}$ is the lowest fee that meets a stated fluidity target and $\lambda$ is compensatory cost. That fee can be found, robustly across scenarios, with the procedure of Section~\ref{sec:numerical}. It is not a maximum defensible premium. A higher fee can be defended only by the further fluidity it buys, which ends at saturation and, under linked payments, at the upper limit of the feasible set; under a policy of the lowest fee meeting a stated standard, the minimum is also the benchmark. Two results change how the question should be framed. Free time and operational floors can make every fee ineffective, which calls for capacity rather than price. Linking blocked-day payments to the tariff can make higher tariffs counterproductive. The strongest remaining assumption is that the party receiving blocked-day payments controls the capacity that prevents them. Testing that assumption, and estimating the actionable-day response, are the next steps.

\section*{Declarations}

\noindent\textbf{Competing interests.} The author is employed by Matson, Inc., a U.S.\ ocean carrier subject to the Commission's jurisdiction. This research was conducted independently, outside the scope of that employment, and uses no data from the employer. The views expressed are the author's alone and do not represent those of Matson, Inc.

\medskip
\noindent\textbf{Funding.} No external funding received.

\medskip
\noindent\textbf{Data and code availability.} No empirical data are used; all parameters are synthetic and listed in Table~\ref{tbl:params} and Section~\ref{sec:detention}. The supplementary material reproduces every number in Tables~\ref{tbl:repositioning} and~\ref{tbl:regimes}--\ref{tbl:detention} and in Figure~\ref{fig:fig2}.

\medskip
\noindent\textbf{Supplementary material.}
\begin{itemize}
\item \emph{Supplementary Data~S1} (\texttt{FMC\_DnD\_Supplementary\_Data\_S1.xlsx}): parameters, the fee grid behind Figure~\ref{fig:fig2}, Tables~\ref{tbl:repositioning} and~\ref{tbl:regimes}--\ref{tbl:detention} as data, and a calculator that recomputes the model in Excel for any fee, parameters and blocked-day regime, with minimum fees and interval ends to the cent.
\item \emph{Supplementary Code~S1}: Code will be available from the author on request.
\end{itemize}

\medskip
\noindent\textbf{Use of AI tools.} Generative AI (Claude, Anthropic) was employed to support proofreading and language enhancement, including improving effectiveness, clarity, refining tone, and correcting grammar. Consensus, an AI-assisted scholarly literature-discovery tool, was used to support literature discovery and source identification.

\appendix

\section{Additional Validation Designs}\label{app:validation}

\noindent\textbf{Hold events.} Containers under government hold accrue charges under some tariffs and not others. The design separates three outcomes: whether a container is held, how long the hold lasts, and how quickly it is picked up after release. A null effect on pickup after release does not rule out earlier prevention. A non-zero effect cannot on its own distinguish liquidity, selection or precaution. Identifying $M$ requires variation in precaution before the hold (for example, entry filed before arrival or trusted-trader status) and its effect on hold incidence and length.

\medskip
\noindent\textbf{The 2024 invoicing rule.} The rule changed several billing channels at once: invoice content, timing and collectability. A comparison with European ports requires container-level exposure measures and contemporaneous regulation in each comparison market, and post-pandemic normalization is a major confounder. It is retained as future work.

\medskip
\noindent\textbf{Merchant versus carrier haulage.} Forwarder associations report waivers and appointment priority for carrier haulage \citep{FIATA2018,CLECAT2020}. Haulage choice is selected, and route mix and contracts differ, so the contrast is descriptive unless an independent change in appointment capacity identifies the effect. Records of who booked each slot, who paid, and whether a viable alternative existed would be needed.

\end{document}